\documentclass[reprint,superscriptaddress,bibnotes,amsmath,amssymb,aps,prl,longbibliography]{revtex4-2}

\usepackage{graphicx}
\usepackage{dcolumn}
\usepackage{bm}
\usepackage{hyperref}

\usepackage{braket}
\usepackage{comment}
\usepackage{overpic} 
\usepackage{svg}
\hypersetup{
  pdftitle={Quantum Metric Length as a Unifying Scale for Dispersionless Magnons},
  pdfauthor={Teng-Fei Ying and Benjamin T. Zhou}
}

\begin{document}

\title{Quantum Metric Length as a Unifying Scale for Dispersionless Magnons}

\author{Teng-Fei Ying}
\author{Benjamin T. Zhou}
\email{tongz@hkust-gz.edu.cn}
\affiliation{Thrust of Advanced Materials \& Quantum Science and Technology Center,
The Hong Kong University of Science and Technology (Guangzhou), 511453, Guangzhou, China}

\date{December 6, 2026}

\begin{abstract}

Magnonic flat-bands have attracted wide recent interest thanks to their potential in unprecedented magnonic applications and fundamental understanding of interacting bosons. However, the role of quantum geometry - an increasingly important concept in understanding interacting fermionic flat-band systems - has hitherto remained largely unknown for dispersionless magnons and bosons in general. Here, we propose a magnonic analog of the quantum metric length (QML) which serves as a unifying length scale that governs the fundamental properties of dispersionless magnons. As a proof of principle, we consider an experimentally realizable Heisenberg chain to demonstrate how the QML controls the boundary localization, hybridization between boundary modes, and coherent transfer time in a completely flat magnon band. Through a combined approach of analytical methods and self-consistent Hartree-Fock theory beyond the linear spin-wave approximation, we further reveal a fundamental scaling law between interaction-induced magnon dispersion and the QML. Our findings establish QML as a unifying scale for dispersionless magnons, which unveils the indispensable role of the quantum metric in interacting bosonic systems. The unique advantage of magnon flat-bands in direct experimental tests of QML concepts is discussed.

\end{abstract}

\maketitle

\textit{Introduction.}---Magnons, the collective excitations of ordered spins~\cite{ChumakEtAl2015Review, PirroEtAl2021Review, YuanEtAl2022Review,ying2026magnons, Harms2024,Nizet2025,Bao2026}, are the natural bosonic carriers of coherent spin information. At the heart of modern magnonics lie the confinement and transfer of magnons~\cite{PirroEtAl2021Review,WagnerEtAl2016Nanochannels,WangEtAl2020DirectionalCoupler}, and topologically protected edge magnons hold the promise for energy-efficient non-volatile magnonic memory devices~\cite{ShindouEtAl2013, ZhangEtAl2026TopologicalMagnonEdgeStates, ZhangEtAl2025ChiralMagnonEdgeStates, BaiEtAl2026FerroelectricMagnons}. The latest experimental discovery of magnon flat-bands~\cite{ChisnellEtAl2015,luo2026flat, TacchiEtAl2023FlatMagnonBands, ChisnellEtAl2015, LuoEtAl2026PyrochloreFlatBand} has sparked broad interest in flat-band magnonics. The vanishing group velocity, however, raises outstanding questions regarding the fundamental properties of a dispersionless magnon: conventional length scales governing the magnon confinement and transfer, such as the coherence lengths, propagation lengths, edge-mode decay lengths, and effective interaction strengths, are all set by the band velocity $v_g$. However, these length scales become ill-defined in the flat-band limit with $v_g=0$. What physical quantity, then, determines the spatial, dynamical, and interaction scales in a magnonic flat-band system?

Similar questions have recently arisen in electronic flat-band systems, and the quantum metric - real part of the quantum geometric tensor measuring the distance between Bloch states in momentum-space~\cite{YuEtAl2025Review, LiuEtAl2025Review, TormaPeottaBernevig2022Review, ProvostVallee1980, MarzariVanderbilt1997, KolodrubetzEtAl2017Review, PeottaTorma2015, JulkuEtAl2016, LiangEtAl2017, ChenLaw2024,Bouzerar2022, Kruchkov2023,ying2026room} - was proposed to provide the fundamental length scales in flat electronic bands~\cite{ChenLaw2024, HuChenLaw2025,  ChauEtAl2026}. This naturally raises the question of whether a similar unifying scale exists for dispersionless magnons. The bosonic nature of magnons further raises the outstanding question regarding whether the new unifying scale alters the correlated bosonic behaviors under interactions.

In this Letter, we propose a magnonic analog of the quantum metric length (QML)~\cite{GuoEtAl2025, MaHuLaw2025, ChauEtAl2026} and unveil its fundamental role in defining a unifying length scale for dispersionless magnons. For concreteness, we consider a Heisenberg model readily realizable in state-of-the-art trapped-ion experiments ~\cite{KatzEtAl2025}. We first use the linear spin-wave theory(LSWT)~\cite{HolsteinPrimakoff1940, IrkhinKataninKatsnelson1999} to obtain an exactly solvable isospectral spin-wave model with two exactly flat magnon bands in the non-interacting limit. This leads us to an exact relation between the QML and the spatial localization of boundary magnons, which governs the finite-size hybridization between boundary modes and coherent transfer time. Importantly, we go beyond the non-interacting LSWT and take thermal magnon interactions into account~\cite{sun2023interacting}. Strikingly, our interacting theory based on a combined approach of analytic derivations and microscopic Hartree-Fock calculations reveals that the interaction-induced dispersion obeys an approximate linear scaling law with the QML. These results establish the QML, in place of band dispersion, as a unifying geometric scale connecting length, time, energy, and bosonic interactions for dispersionless magnons.

\begin{figure}[tbp]
\centering
\includegraphics[width=0.98\linewidth]{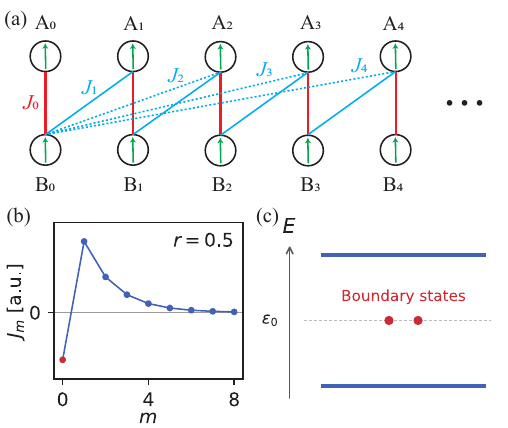}
 \caption{(a) Two-sublattice spin chain in the spin-polarized state (green arrows). Red bonds denote antiferromagnetic intracell exchange $J_0$, and blue bonds denote ferromagnetic intercell exchanges $J_{m\geq1}$. Only representative long-range bonds are shown. (b) Values of $J_m$ for $r=0.5$ are shown as an example, following Eq.~\eqref{eq:exchange-sequence}. (c) Schematic spectrum with open boundaries: two flat bulk levels at $\epsilon_0\pm t$ (blue) and two edge modes near $\epsilon_0$ (red).}
\label{fig:isospectral}
\end{figure}

\textit{Isospectral topological magnon flat bands.}---
We consider a 1D Heisenberg model with two spins on sublattice sites $A_n$ and $B_n$ per unit cell (Fig.~\ref{fig:isospectral}(a)). Both sites have spatial coordinates $na$, where $a$ is the lattice constant. The Heisenberg exchange coupling connects $B_n$ to $A_{n+m}$, while intra-sublattice ($A_n(B_n) - A_{n+m}(B_{n+m})$) coupling is set to be zero. The spin Hamiltonian is given by:
\begin{equation}
\hat H=-\sum_n\sum_{m=0}^{\infty}J_m\mathbf S_{nB}\cdot\mathbf S_{n+m,A}
-h\sum_{n,\alpha=A,B}S^z_{n\alpha},
\label{eq:spin-model}
\end{equation}
where $h$ denotes the Zeeman field. We denote the spin-spin couplings as
\begin{equation}
SJ_0=-tr,\ SJ_m=t(1-r^2)r^{m-1}\quad(m\geq1),
\label{eq:exchange-sequence}
\end{equation}
where $S$ is the total spin magnitude, $t>0$ sets the scale of the effective magnon hopping matrix elements $-SJ_m$, and $0\leq r<1$ is a dimensionless decay factor. The spin-spin coupling parameters above are obtained from exact exchange integrals~\cite{JonesVerresen2023}. A similar exponential decay with separation has been measured for
photon-mediated couplings between superconducting qubits in a topological waveguide~\cite{KimEtAl2021}. For $r>0$, the intra-cell exchange is antiferromagnetic, whereas the inter-cell exchanges are ferromagnetic and decay geometrically (Fig.~\ref{fig:isospectral}(b)). The model in Eq.~\ref{eq:exchange-sequence} can be readily implemented in state-of-the-art trapped-ion experiments: a programmable ion chain could realize the finite $S=1/2$ model, with alternating ions encoding the $A$ and $B$ sites~\cite{KatzEtAl2025}. Raman pulse phases and durations control the signs and strengths of $J_m$, while additional spin rotations enable Heisenberg exchange~\cite{wu2025qubits}. The Zeeman field $h$ can be generated and controlled by Laser detuning.

Our starting point is a fully spin-polarized ground state aligned along $+z$, which can be easily achieved with a sufficiently large uniform Zeeman field $h=\epsilon_0-t$ with $\epsilon_0>3t$. Expanding about the spin-polarized ground state using the Holstein-Primakoff (HP) transformation~\cite{HolsteinPrimakoff1940}, $S_i^z=S-c_i^\dagger c_i$ and $S_i^+\simeq\sqrt{2S}\,c_i$, one arrives at a quadratic magnon Hamiltonian mimicking a 1D tight-binding model (see Sec.~\ref{sec:sm_spin_wave}): each exchange bond contributes an onsite term $SJ_m$ at both endpoints and a hopping amplitude $-SJ_m$. Since $S\sum_mJ_m=t$, the bulk onsite energy is $\epsilon_0$ for every $r$. With $c_{n\alpha}=N^{-1/2}\sum_ke^{ikna}c_{k\alpha}$ and $\Psi_k=(a_k,b_k)^T$, LSWT gives $\hat H_2=\sum_k\Psi_k^\dagger\mathcal H_r(k)\Psi_k$, where
\begin{equation}
\begin{aligned}
\mathcal H_r(k)&=\epsilon_0\mathbb{I}-t
\begin{pmatrix}0&q_r(k)\\q_r^*(k)&0\end{pmatrix},\\
q_r(k)=-r+&(1-r^2)\sum_{m=1}^{\infty}r^{m-1}e^{-imka}
=\frac{e^{-ika}-r}{1-re^{-ika}}.
\end{aligned}
\label{eq:bloch-model}
\end{equation}

Since $|q_r(k)|=1$, the two magnon bands are exactly flat with energies $E_\pm=\epsilon_0\pm t$. The Bloch Hamiltonian possesses chiral symmetry about $\epsilon_0$ and remains continuously connected to the fully dimerized topological Su-Schrieffer-Heeger (SSH) model at $r=0$~\cite{SuSchriefferHeeger1979,JonesVerresen2023}.
Thus, varying $r$ within $0\leq r<1$ modifies the Bloch eigenstates while preserving both the bulk spectrum and the
winding number $|\nu|=1$.

For an open chain, we compensate the coordination-dependent exchange shifts by choosing local fields $h_i=\epsilon_0-S\sum_{j\,\mathrm{retained}}J_{ij}$. This preserves the uniform magnon onsite energy and the shifted chiral symmetry at the boundary. A semi-infinite chain then supports one end magnon at $E=\epsilon_0$. For $N$ complete cells, the two end modes hybridize into levels $E_{\mathrm{edge},\pm}=\epsilon_0\pm tr^N\approx\epsilon_0$ as $N\to +\infty$, approaching the energy of $\epsilon_0$ exponentially with system size, as shown in Fig.~\ref{fig:isospectral}(c).

\begin{figure}
    \centering
    \includegraphics[width=0.98\linewidth]{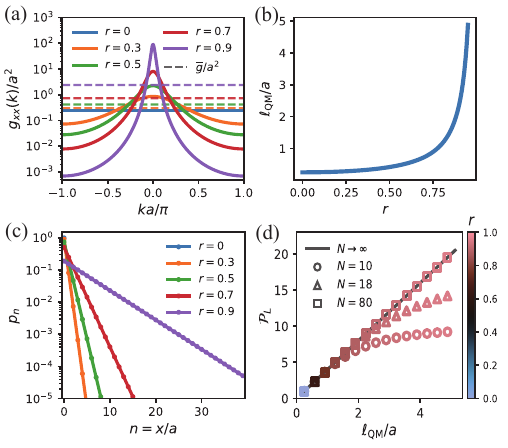}
\caption{%
(a) Quantum metric $g_{xx}(k)/a^2$ for representative values of $r$ in the first Brillouin zone. Dashed lines indicate the corresponding Brillouin-zone averages $\overline g_{xx}/a^2$.
(b) Quantum metric length $\ell_{\mathrm{QM}}/a$ as a function of $r$.
(c) Normalized probability $p_n$ of the left boundary magnon in a semi-infinite chain, showing its increasing spatial extent with $r$.
(d) Participation number of the boundary state $\mathcal P_L$ versus $\ell_{\mathrm{QM}}/a$ for chains of $N=10$, $18$, and $80$ unit cells. The solid line denotes the analytical semi-infinite relation $a\mathcal P_L=4\ell_{\mathrm{QM}}$, and marker colors indicate $r$. Deviations for shorter chains reflect finite-size saturation of the boundary-state extent.}
\label{fig:QML_localization}
\end{figure}

\textit{Quantum metric and boundary localization.}---
Although the bulk energies and winding number are independent of $r$, the quantum metric is completely tunable. This metric, which measures the change of a Bloch state with momentum~\cite{MarzariVanderbilt1997,YuEtAl2025Review,LiuEtAl2025Review}, is defined by
\(
g_{xx}(k)=\langle\partial_k u_\pm|\partial_k u_\pm\rangle
-|\langle u_\pm|\partial_k u_\pm\rangle|^2.
\)
The normalized eigenvectors of Eq.~\eqref{eq:bloch-model} are $|u_\pm(k)\rangle=(\mp q_r(k),1)^T/\sqrt{2}$. Substituting these states into the definition of the quantum metric and using $|q_r(k)|=1$ gives the same metric for both bands,
\begin{equation}
g_{xx}(k)=\frac{a^2}{4}\frac{(1-r^2)^2}{[1+r^2-2r\cos(ka)]^2}.
\label{eq:band-metric}
\end{equation}
As shown in Fig.~\ref{fig:QML_localization}(a), increasing $r$ enhances and narrows the metric peak around $k=0$, whereas the horizontal dashed lines indicate its average value in the Brillouin zone.
The Brillouin-zone average and the corresponding QML therefore are~\cite{ChenLaw2024,ChauEtAl2026} (see Sec.~\ref{sec:sm_metric_boundary})
\begin{equation}
\begin{aligned}
\overline g_{xx}
=\frac{a^2}{4}\frac{1+r^2}{1-r^2},~
\ell_{\mathrm{QM}}\equiv\frac{\overline g_{xx}}{a}
=\frac{a}{4}\frac{1+r^2}{1-r^2}.
\end{aligned}
\label{eq:average-metric}
\end{equation}
Thus, the QML increases continuously with $r$ as shown in Fig.~\ref{fig:QML_localization}(b).

The quantum metric in determining the Wannier spread of a bulk flat band has been studied in graphene heterostructures~\cite{wittWehling2026real}.
To examine how the QML controls edge-mode localization, we consider a semi-infinite chain of complete cells
$n\geq0$ with the compensating fields introduced above.
At $E=\epsilon_0$, the left boundary mode occupies only sublattice $A$. An ansatz $A_n\propto\lambda^n$ satisfies $\sum_{m\geq0}SJ_m\lambda^m=t(\lambda-r)/(1-r\lambda)=0$, giving $\lambda=r$. The normalized state is
\(
|\psi_L\rangle=\sqrt{1-r^2}\sum_{n=0}^{\infty}r^n|n,A\rangle,
\ E_L=\epsilon_0,
\)
where $|n,A\rangle$ denotes a normalized spin flip on $A_n$.
Its probability distribution and amplitude decay length are
\(
p_n=(1-r^2)r^{2n},\ \xi_L=\frac{a}{-\ln r},
\)
with $\xi_L=0$ at $r=0$ in the dimerized SSH limit. Figure~\ref{fig:QML_localization}(c) illustrates the progressively slower decay of the boundary states as $r$ increases.

We quantify the real-space extent of the boundary state by calculating the participation number defined by $\mathcal P_L=(\sum_np_n^2)^{-1}$, which measures the effective number of occupied cells. The associated participation length $a\mathcal P_L$ then measures the effective occupied length along the chain. Strikingly, summing the geometric distribution yields
\begin{equation}
a\mathcal P_L=a\frac{1+r^2}{1-r^2}
=4\ell_{\mathrm{QM}},
\label{eq:metric-boundary-relations}
\end{equation}
which is only determined by the QML at a given lattice constant.
Figure~\ref{fig:QML_localization}(d) compares this semi-infinite prediction with finite-chain results. The $N=80$ results follow the linear relation over the plotted range, whereas shorter chains (see $N=18$ and $N=10$ in Fig.~\ref{fig:QML_localization}(d)) deviate at larger $\ell_{\mathrm{QM}}$ as the boundary state extends across the sample and its participation number saturates.
The exact relation in Eq.~\eqref{eq:metric-boundary-relations} shows that, within this flat-band model, the bulk QML determines the boundary-state extent as a fundamental length scale. Increasing $\ell_{\mathrm{QM}}$ spreads the edge magnon in real space while the bulk bands and winding remain fixed.

For a finite chain of \(N\) complete cells, the two boundary modes hybridize with an energy splitting \(\Delta E=2tr^N\). For \(\ell_{\rm QM}\gg a\), this reduces to \(\Delta E\simeq 2te^{-Na/(4\ell_{\rm QM})}\), establishing the QML as the characteristic length governing boundary hybridization.

\begin{figure}
    \centering
    \includegraphics[width=1\linewidth]{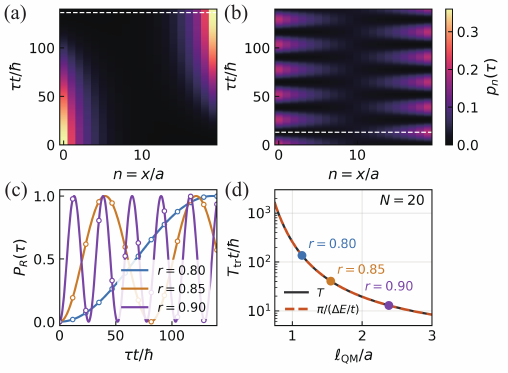}
    \caption{
(a),(b) Probability per cell $p_n(\tau)$ for $r=0.80$ and $0.90$, respectively, starting from the left-localized boundary component. White dashed lines mark the first complete transfer.
(c) Occupation probability $P_R(\tau)$ of the right boundary mode.
(d) Dimensionless transfer time $T_{\rm tr}t/\hbar$ versus quantum metric length $\ell_{\rm QM}/a$.
The solid curve shows the analytical transfer time, while the dashed curve shows $\pi/(\Delta E/t)$,
with \(\Delta E=E_+-E_-\) denoting the energy splitting between the two edge states, obtained by numerical diagonalization of the finite-chain Hamiltonian.
All results use $N=20$ unit cells with compensated open boundaries.}
\label{fig:edge_transfer}
\end{figure}

\textit{Quantum metric and coherent boundary transfer.}---
The spatial extent of boundary magnons also controls their coherent transfer across a finite chain~\cite{LangBuchler2017,MeiEtAl2018}. For $N$ complete cells with compensated boundaries, let $|\psi_L\rangle$ and $|\psi_R\rangle$ denote the left- and right-localized boundary components, normalized over the finite chain. Their amplitudes are proportional to $r^n$ on sublattice $A$ and $r^{N-1-n}$ on sublattice $B$, respectively. These components span an invariant subspace with coupling $J_{\mathrm{LR}}=tr^N$, giving the boundary doublet $\epsilon_0\pm J_{\mathrm{LR}}$. The energy splitting between these two hybridized edge states is $\Delta E=2J_{\mathrm{LR}}=2tr^N$.

An excitation initially prepared in $|\psi_L\rangle$ therefore undergoes coherent oscillations between the two boundaries, with
\(
P_R(\tau)=|\langle\psi_R|\psi(\tau)\rangle|^2
=\sin^2\!\left(\frac{tr^N\tau}{\hbar}\right).
\)
Figures~\ref{fig:edge_transfer}(a),(b) show the exchange of probability between the two boundary profiles, while Fig.~\ref{fig:edge_transfer}(c) confirms the analytical oscillations by full-chain time evolution. Using the relation between $r$ and $\ell_{\mathrm{QM}}$, the first complete transfer occurs at
\begin{equation}
\begin{aligned}
T_{\rm tr}
=\frac{\pi\hbar}{\Delta E}
=\frac{\pi\hbar}{2tr^N}
=\frac{\pi\hbar}{2t}
\left(\frac{4\ell_{\mathrm{QM}}+a}
{4\ell_{\mathrm{QM}}-a}\right)^{N/2},
\end{aligned}
\label{eq:metric-transfer-time}
\end{equation}
which is shown in Fig.~\ref{fig:edge_transfer}(d) with $\Delta E$, the edge-state splitting, obtained by numerical diagonalization of the finite-chain Hamiltonian.
This relation follows from coherent Rabi oscillations between the two boundary modes~\cite{LonghiEtAl2019} (see Sec.~\ref{sec:sm_transfer}).
At fixed $N$ and $t$, increasing the QML strengthens the boundary hybridization and shortens the transfer time. In the SSH limit, at $r=0$, the two ends decouple and $T_{\rm tr}\to\infty$. Therefore, the QML governs both the spatial localization of boundary magnons and the time scale of their coherent transfer, enabling geometric control of magnon dynamics at fixed bulk dispersion.

\begin{figure}
    \centering
    \includegraphics[width=0.98\linewidth]{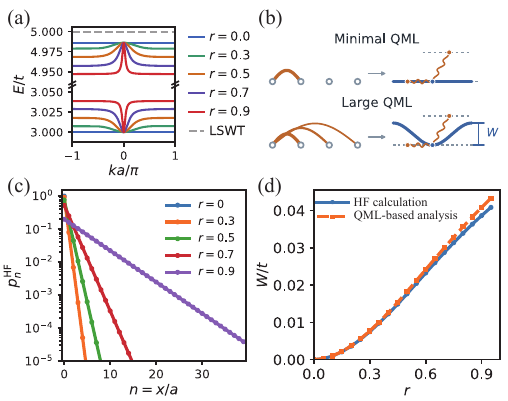}
    \caption{
(a) Renormalized magnon bands from self-consistent HF calculations including the magnon-magnon interaction $\hat H_4$, for the indicated values of $r$. Gray dashed lines denote the LSWT energies.
(b) Schematic of the thermal magnon interactions renormalized hopping, weakening the destructive interference that keeps the bare bands flat and producing a QML-dependent bandwidth \(W\).
(c) Normalized probability per cell, $p_n^{\mathrm{HF}}=\sum_{\alpha=A,B}|\psi_L^{\mathrm{HF}}(n,\alpha)|^2$, of the left-localized component of the HF boundary state, showing increasing spatial extent with $r$. The open chain contains $N=80$ unit cells.
(d) Interaction-induced bandwidth $W/t$ versus $r$. HF results (solid blue line) and the leading-order prediction based on the QML (dashed orange line). The two HF bands have the same bandwidth.
Parameters in the HF calculation are $S=1$, $\epsilon_0=4t$, $k_BT=t$, and $\mu=0$, corresponding to a bulk field $h=3t$.}
    \label{fig:H4_magnon_HF}
\end{figure}

\textit{Quantum-metric-induced finite dispersion in the interacting limit.}---
Having established the consequences in the non-interacting limit using the LSWT method, we now address the role of the quantum metric in thermal magnon interactions. At finite temperature, nonzero bosonic occupation facilitates non-negligible interactions among the large number of dispersionless magnons living in the flat-band. To expose the dominant interaction effects, we expand the HP representation beyond LSWT to obtain the leading quartic interaction terms~\cite{HolsteinPrimakoff1940, Oguchi1960}:
\begin{equation}
\begin{aligned}
\hat H_4={}&\sum_n\sum_{m\geq0}J_m\Bigl[-\hat n_{n+m,A}\hat n_{nB}\\
&+\frac14\bigl\{a_{n+m}^\dagger
(\hat n_{n+m,A}+\hat n_{nB})b_n+\mathrm{H.c.}\bigr\}\Bigr].
\end{aligned}
\label{eq:quartic-interaction}
\end{equation}
Here $a_n=c_{nA}$, $b_n=c_{nB}$, and $\hat n_{n\alpha}=c_{n\alpha}^\dagger c_{n\alpha}$. Clearly, the dominant terms include the density-density interaction and occupation-dependent hopping, with their energy scales given by $t/S$.

Next, we apply the self-consistent Hartree-Fock (HF) method~\cite{Oguchi1960,IrkhinKataninKatsnelson1999}, with the ground state satisfying $\langle c_i\rangle=\langle c_ic_j\rangle=0$. The mean fields include uniform density $\bar n$ and bond coherence order $\chi_m=\langle a_{n+m}^\dagger b_n\rangle$, and the corresponding mean-field Hamiltonian derived from Eq.~\eqref{eq:quartic-interaction} is given in a quadratic form. Its eigenvectors and Bose occupations update the mean fields, which are iterated to self-consistent solutions under $\mu=0$ and each fixed parameter choice of $J_m$ and $h$ in Eq.\ref{eq:spin-model}. The HF approximation remains valid for dilute spin depletion: $\bar n/S\ll1$, and recovers the non-interacting bands as $T\to0$. Detailed derivations of the HF mean-field Hamiltonian are given in Sec.~\ref{sec:sm_hf} of the Supplemental Material.

The correlated magnon bands under the HF approximation are shown in Fig.~\ref{fig:H4_magnon_HF}(a). It is evident that, even though the bare bands are identically flat under different values of $r$, thermal interactions generate a finite dispersion, with the interaction-induced bandwidth increasing with the quantum metric characterized by $r$. On the symmetric HF branch, the two bands have equal bandwidths, while the lower uniform-precession mode remains at $E_-^{\mathrm{HF}}(0)=h$. With the original compensation fields held fixed, the open-chain HF profiles also retain the increasing boundary-state extent with bare QML, as shown in Fig.~\ref{fig:H4_magnon_HF}(c), with a weak renormalization of the LSWT participation relation in Fig.~\ref{fig:QML_localization}(d).

The mechanism for quantum-metric-induced interacting bandwidth is illustrated schematically in Fig.~\ref{fig:H4_magnon_HF}(b): thermal magnons renormalize the hopping along each exchange path. A bond with bare weight $\alpha_m=SJ_m/t$ contributes to the HF correction with weight $\alpha_m^2$. In the SSH limit without quantum-metric corrections ($r=0$), only one path contributes, and the interacting bands remain flat. For $r>0$, the quantum-metric correction modifies the relative weights among all different paths, disrupting the original destructive interference in the non-interacting limit that suppresses magnon kinetic energy. In momentum space, the HF energy shift depends on differences in the relative sublattice phase across
the Brillouin zone. As $r$ increases, this phase varies most rapidly in a narrowing region around $k=0$, which agrees with the peak value of $g_{xx}(k)$ around $k=0$ in Fig.~\ref{fig:QML_localization}(a). This explicitly reveals that the sharp bending and strong dispersion of the interacting bands near $k=0$ in Fig.~\ref{fig:H4_magnon_HF}(a) originate from quantum-metric effects.

To reveal the explicit dependence of the interacting bandwidth on the quantum metric, we derive a closed-form expression of the interacting bandwidth as a function of QML:
\begin{equation}
W_{\mathrm{QML}}=t\eta_0\,
\mathcal F\!\left(\frac{4\ell_{\mathrm{QM}}}{a}\right),
\label{eq:qml-bandwidth}
\end{equation}
where $\eta_0=(n_-^{(0)}-n_+^{(0)})/(2S)$ with the bare occupations $n_\pm^{(0)}=\{\exp[(\epsilon_0\pm t)/(k_BT)]-1\}^{-1}$.
We leave the detailed functional form of $\mathcal F$ in Sec.~\ref{sec:sm_qml_width} of the Supplemental Material, while presenting its asymptotic behaviors here under limiting cases: in the SSH limit with $r = 0$, $\mathcal F$ scales linearly with $(\ell_{\mathrm{QM}}-a/4)$; at large $\ell_{\mathrm{QM}}$, $\mathcal F$ goes as $2-a/(2\ell_{\mathrm{QM}})$. This accounts for why the bandwidth grows linearly near $r = 0$ and approaches $2t\eta_0$ at large QML. As shown in Fig.~\ref{fig:H4_magnon_HF}(d), the bandwidth predicted by the analytic expression in Eq.~\ref{eq:qml-bandwidth} finds nearly perfect agreement with the self-consistent HF calculations which automatically encode quantum-metric effects in the Fock exchange terms~\cite{abouelkomsan2023quantum, ying2026room}.

\textit{Conclusion and Outlooks.}---
In this Letter, we have established the QML as a unifying geometric scale for the length, energy, and time scales of magnonic flat bands. Importantly, our interacting theory beyond LSWT reveals a fundamental scaling law between the interaction-induced bandwidth and the QML. For the first time, these findings reveal the critical and unique role of quantum metric in an interacting bosonic flat-band, and further call for future efforts on the study of quantum geometry in bosonic flat-band systems.

Last but not least, we point out the unique advantage of magnon flat-bands over electronic systems in terms of experimental verification of QML-related concepts. To verify the role of QML in electronic flat-bands, one requires tunable hopping amplitudes in all ranges to study the evolution of the quantum metric~\cite{ChauEtAl2026, GuoEtAl2025}.
Such a level of control is challenging, if not impossible, to achieve in crystalline materials.
Our spin chain set-up for magnon flat-bands, on the other hand, naturally overcomes this technical bottleneck: the parameter $r$, which controls the QML, is encoded in the hierarchy of $J_m$ up to all orders, with all their strengths programmable under state-of-the-art trapped-ion experiments~\cite{KatzEtAl2025}. This enables free tuning of the quantum metric in the 1D Heisenberg chain while keeping the bulk spectrum and topology unchanged, thus allowing direct experimental tests for all predicted scaling laws as a function of QML.

\vspace{1cm}
\textit{Acknowledgements.}---The authors thank K. T. Law, Erik G. C. P. van Loon, Jin-Xin Hu, Xuzhe Ying, Jianqi Zhong, and Lu-Yao Zhong for inspiring discussions. B.T.Z. acknowledges the support of NSFC-Young Scientists Fund through Grant No.12504194, Guangdong Provincial Quantum Science Strategic Initiative (Grant No. GDZX2501004), Guangdong Provincial Talents Program 2025D03J0006, and Start-up Fund of HKUST(GZ) through Grant No. G0101000263.

\bibliography{reference}

\clearpage
\onecolumngrid
\section*{Supplementary Material:\\ Quantum Metric Length as a Unifying Scale for Dispersionless Magnons}

\setcounter{secnumdepth}{1}
\setcounter{section}{0}
\renewcommand{\thesection}{S\arabic{section}}
\renewcommand{\theHsection}{supp.\arabic{section}}
\setcounter{figure}{0}
\renewcommand{\thefigure}{S\arabic{figure}}
\renewcommand{\theHfigure}{supp.\arabic{figure}}
\setcounter{table}{0}
\renewcommand{\thetable}{S\arabic{table}}
\renewcommand{\theHtable}{supp.\arabic{table}}
\setcounter{equation}{0}
\renewcommand{\theequation}{S\arabic{equation}}
\renewcommand{\theHequation}{supp.\arabic{equation}}
\setlength{\parindent}{2em}

\section{Spin-wave Hamiltonian}
\label{sec:sm_spin_wave}

We use dimensionless spin operators of spin $S$ and count each exchange bond once:
\begin{equation}
\hat H=-\sum_n\sum_{m\geq0}J_m\mathbf S_{n+m,A}\cdot\mathbf S_{nB}
-\sum_i h_i S_i^z,\
SJ_0=-tr,\ SJ_{m\geq1}=t(1-r^2)r^{m-1}.
\label{eq:sm_spin}
\end{equation}
Here the cell index $n$ runs over all integers in the bulk, $t>0$, and $0\leq r<1$. For an open chain, only bonds with both endpoints in the sample are retained. The longitudinal fields $h_i$ have units of energy. A sufficient condition for the fully polarized reference state is $h_i\geq h=\epsilon_0-t>2tr$, satisfied by $\epsilon_0>3t$ and the compensation fields below. Indeed, the antiferromagnetic intracell dimers saturate at $2S|J_0|=2tr$. Allocating the uniform field $h$ to these disjoint dimers makes the polarized state their common ground state; it also minimizes every intercell ferromagnetic bond and every excess field $h_i-h\geq0$.

Writing $\hat n_i=c_i^\dagger c_i$, the Holstein--Primakoff representation~\cite{HolsteinPrimakoff1940} gives
\begin{equation}
S_i^z=S-\hat n_i,\
S_i^+=\sqrt{2S}\left(c_i-\frac{\hat n_i c_i}{4S}+\cdots\right),\
S_i^-=\sqrt{2S}\left(c_i^\dagger-\frac{c_i^\dagger\hat n_i}{4S}+\cdots\right).
\label{eq:sm_hp}
\end{equation}
Preserving this operator ordering, a bond between distinct sites contributes
\begin{equation}
\begin{aligned}
-J_{ij}\mathbf S_i\cdot\mathbf S_j={}&-J_{ij}S^2
+SJ_{ij}(\hat n_i+\hat n_j-c_i^\dagger c_j-c_j^\dagger c_i)
+J_{ij}\left[-\hat n_i\hat n_j
+\frac14\left\{c_i^\dagger(\hat n_i+\hat n_j)c_j+\mathrm{H.c.}\right\}\right]+\cdots.
\end{aligned}
\label{eq:sm_bond}
\end{equation}
The Zeeman term contributes only a constant and $h_i\hat n_i$. Thus $\hat H=E_{\mathrm{FM}}+\hat H_2+\hat H_4+\cdots$, with
\begin{equation}
\begin{aligned}
\hat H_2&=\sum_i\left(h_i+S\sum_{j\,\mathrm{retained}}J_{ij}\right)\hat n_i
-S\sum_{\langle ij\rangle}J_{ij}(c_i^\dagger c_j+\mathrm{H.c.}),\\
\hat H_4&=\sum_{\langle ij\rangle}J_{ij}\left[-\hat n_i\hat n_j
+\frac14\left\{c_i^\dagger(\hat n_i+\hat n_j)c_j+\mathrm{H.c.}\right\}\right].
\end{aligned}
\label{eq:sm_h2h4}
\end{equation}
Here $\langle ij\rangle$ denotes the retained bonds, counted once. Both quartic terms are normal ordered, have scale $t/S$ at fixed $t$, and conserve magnon number. The quadratic matrix is exact in the one-magnon sector for any $S$. $\hat H_4$ is the leading term in the $1/S$ expansion. The omitted bond terms start at order $J_{ij}/S$ for fixed dilute occupations.

Since $S\sum_mJ_m=t$, the bulk field $h=\epsilon_0-t$ gives the on-site energy $\epsilon_0$. With $c_{n\alpha}=N^{-1/2}\sum_k e^{ikna}c_{k\alpha}$ and $\Psi_k=(a_k,b_k)^T$, the hopping sum is
\begin{equation}
\mathcal H_r(k)=\epsilon_0 I-t\begin{pmatrix}0&q_r(k)\\q_r(k)^*&0\end{pmatrix},\
q_r(k)=-r+(1-r^2)\sum_{m\geq1}r^{m-1}e^{-ikma}
=\frac{e^{-ika}-r}{1-re^{-ika}}.
\label{eq:sm_bloch}
\end{equation}
For real $k$, $|q_r(k)|=1$, yielding $E_\pm=\epsilon_0\pm t$.
For an open chain of $N$ complete cells, $0\leq n<N$, the missing exchange shifts are compensated by
\begin{equation}
\begin{aligned}
h_{nA}&=\epsilon_0-t+t(1+r)r^n,\\
h_{nB}&=\epsilon_0-t+t(1+r)r^{N-1-n}.
\end{aligned}
\label{eq:sm_fields}
\end{equation}
These fields follow from $h_i=\epsilon_0-S\sum_{j\,\mathrm{retained}}J_{ij}$ and preserve a uniform bare onsite energy. In the semi-infinite limit, $h_{nB}=\epsilon_0-t$. The compensated termination is used throughout the boundary calculations.
\section{Quantum metric and boundary states}
\label{sec:sm_metric_boundary}

Both sublattices have longitudinal coordinate $na$, fixing the orbital embedding used for the metric. The normalized eigenvectors are $|u_\pm(k)\rangle=(\mp q_r(k),1)^T/\sqrt2$. Writing $q_r=e^{i\phi_r}$ gives
\begin{equation}
g_{xx}(k)=\frac14|\partial_kq_r(k)|^2
=\frac{a^2}{4}\frac{(1-r^2)^2}{[1+r^2-2r\cos(ka)]^2},\
\partial_k\phi_r=-a\frac{1-r^2}{1+r^2-2r\cos(ka)}.
\label{eq:sm_metric}
\end{equation}
Using $\int_{-\pi}^{\pi}d\theta\,[1+r^2-2r\cos\theta]^{-2}=2\pi(1+r^2)/(1-r^2)^3$, one obtains
\begin{equation}
\overline g_{xx}=\frac{a}{2\pi}\int_{-\pi/a}^{\pi/a}g_{xx}(k)\,dk
=\frac{a^2}{4}\frac{1+r^2}{1-r^2},\
\ell_{\mathrm{QM}}\equiv\frac{\overline g_{xx}}a
=\frac a4\frac{1+r^2}{1-r^2}.
\label{eq:sm_qml}
\end{equation}
The winding of $q_r$ is $-1$ for all $r<1$, because $q_r(z)=(z-r)/(1-rz)$ has one zero inside the unit circle, traversed clockwise by $z=e^{-ika}$.

At the left boundary of a semi-infinite compensated chain, a state at $E=\epsilon_0$ may occupy sublattice $A$ alone. Substituting $A_n\propto\lambda^n$ into the equation on $B_n$ gives $\sum_mSJ_m\lambda^m=t(\lambda-r)/(1-r\lambda)=0$, hence $\lambda=r$. Its normalized profile is $p_n=(1-r^2)r^{2n}$. For $0<r<1$, the amplitude decay length is $\xi_L=a/(-\ln r)$, at $r=0$, the mode occupies a single site.

The finite-chain solution can be obtained without an overlap approximation. In the basis $(A_0,\ldots,A_{N-1},B_0,\ldots,B_{N-1})$,
\begin{equation}
H_N=\epsilon_0 I-t\begin{pmatrix}0&Q_N\\Q_N^\dagger&0\end{pmatrix},\
(Q_N)_{ij}=\begin{cases}
-r,&i=j,\\
(1-r^2)r^{i-j-1},&i>j,\\
0,&i<j.
\end{cases}
\label{eq:sm_finite_matrix}
\end{equation}
All bonds that fit within the chain are included. Let $v_n=r^n$ and $w_n=r^{N-1-n}$. Summing the geometric series gives
\begin{equation}
Q_NQ_N^\dagger=I-(1-r^2)vv^\dagger,\
Q_N^\dagger v=-r^Nw,\ Q_Nw=-r^Nv.
\label{eq:sm_rank_one}
\end{equation}
Since $v^\dagger v=(1-r^{2N})/(1-r^2)$, the singular values of $Q_N$ are $1$ ($N-1$ times) and $r^N$. The spectrum therefore consists of $N-1$ levels at each of $\epsilon_0\pm t$ and a boundary doublet $\epsilon_0\pm tr^N$.

The orthonormal boundary components are
\begin{equation}
|L\rangle=C_N\sum_{n=0}^{N-1}r^n|n,A\rangle,\
|R\rangle=C_N\sum_{n=0}^{N-1}r^{N-1-n}|n,B\rangle,\
C_N=\sqrt{\frac{1-r^2}{1-r^{2N}}}.
\label{eq:sm_lr}
\end{equation}
Their energy eigenstates are $(|L\rangle\pm|R\rangle)/\sqrt2$; a localized component is not a stationary eigenstate when $r>0$. Its participation number follows directly from $p_n^{(N)}=C_N^2r^{2n}$:
\begin{equation}
\mathcal P_L^{(N)}=\left[\sum_n(p_n^{(N)})^2\right]^{-1}
=\frac{1+r^2}{1-r^2}\frac{1-r^{2N}}{1+r^{2N}}
\xrightarrow{N\to\infty}\frac{4\ell_{\mathrm{QM}}}{a}.
\label{eq:sm_participation}
\end{equation}
At fixed $N$, $\mathcal P_L^{(N)}\to N$ as $r\to1^-$. Thus the finite-size deviations from $a\mathcal P_L=4\ell_{\mathrm{QM}}$ arise from saturation of the occupied length. The semi-infinite participation length $a\mathcal P_L$ and amplitude decay length $\xi_L$ coincide asymptotically for large QML, but are distinct at general $r$. The boundary doublet is separated from the flat levels by $t(1-r^N)$; this separation vanishes as the components spread across a fixed finite chain.
\section{Coherent transfer between the boundary modes}
\label{sec:sm_transfer}

Equation~\eqref{eq:sm_rank_one} implies $(H_N-\epsilon_0)|L\rangle=tr^N|R\rangle$ and $(H_N-\epsilon_0)|R\rangle=tr^N|L\rangle$. Consequently, the boundary components span an exact invariant subspace with
\begin{equation}
H_{\mathrm{edge}}=\epsilon_0 I+J_{\mathrm{LR}}\sigma_x,\ J_{\mathrm{LR}}=tr^N.
\label{eq:sm_edge_h}
\end{equation}
An excitation initially in $|L\rangle$ evolves as
\begin{equation}
|\psi(\tau)\rangle=e^{-i\epsilon_0\tau/\hbar}
\left[\cos\theta_\tau\,|L\rangle-i\sin\theta_\tau\,|R\rangle\right],\
\theta_\tau=\frac{tr^N\tau}{\hbar}.
\label{eq:sm_evolution}
\end{equation}
The right-mode occupation and probability per cell are therefore
\begin{equation}
P_R(\tau)=|\langle R|\psi(\tau)\rangle|^2=\sin^2\theta_\tau,\
p_n(\tau)=C_N^2\left[r^{2n}\cos^2\theta_\tau+r^{2(N-1-n)}\sin^2\theta_\tau\right].
\label{eq:sm_transfer_observables}
\end{equation}
No interference term appears in $p_n$ because the two components occupy different sublattices. Perfect transfer here refers to the entire normalized boundary mode. A spin flip confined to the first site also excites bulk states and is a different initial condition.

For $r>0$, the first complete transfer occurs at
\begin{equation}
T=\frac{\pi\hbar}{2tr^N}
=\frac{\pi\hbar}{2t}
\left(\frac{4\ell_{\mathrm{QM}}+a}{4\ell_{\mathrm{QM}}-a}\right)^{N/2}.
\label{eq:sm_transfer_time}
\end{equation}
The doublet splitting is $\Delta E=2tr^N=2t\exp(-Na/\xi_L)$ and, for fixed $N$ and $\ell_{\mathrm{QM}}\gg a$, $\Delta E\simeq2t\exp[-Na/(4\ell_{\mathrm{QM}})]$. Increasing QML thus enhances hybridization at fixed $N$. At $r=0$, the ends decouple, and $T$ diverges. As $r\to1^-$ at fixed $N$, the components become extended, so the short transfer time no longer describes transfer between sharply localized endpoints.

Numerically, we diagonalize the full $2N\times2N$ matrix, $H_NV_\lambda=E_\lambda V_\lambda$, and compute
\begin{equation}
|\psi(\tau)\rangle=\sum_{\lambda=1}^{2N}
e^{-iE_\lambda\tau/\hbar}V_\lambda(V_\lambda^\dagger L).
\label{eq:sm_full_evolution}
\end{equation}
The observables follow from $P_R(\tau)=|R^\dagger\psi(\tau)|^2$ and $p_n(\tau)=\sum_\alpha|\psi_{n\alpha}(\tau)|^2$, while the doublet gives $T=\pi\hbar/(E_{\mathrm{edge},+}-E_{\mathrm{edge},-})$.

\section{Self-consistent Hartree-Fock method}
\label{sec:sm_hf}

We decouple the complete leading quartic interaction in a normal Gaussian state~\cite{Oguchi1960}, with $\langle c_i\rangle=\langle c_ic_j\rangle=0$. Define $C_{ij}=\langle c_i^\dagger c_j\rangle$ and $n_i=C_{ii}$. Wick contraction of a single bond gives
\begin{equation}
\langle\hat H_{4,ij}\rangle
=J_{ij}\left[-n_in_j-|C_{ij}|^2+(n_i+n_j)\operatorname{Re}C_{ij}\right].
\label{eq:sm_wick_energy}
\end{equation}
The first two terms are the Hartree and Fock contributions of the density interaction; the last term comes from occupation-dependent hopping. Varying this energy with respect to $C_{ij}$ gives $\hat H_{\mathrm{HF}}=\hat H_2+\sum_{ij}\Sigma_{ij}c_i^\dagger c_j+\mathrm{const.}$, where
\begin{equation}
\Sigma_{ii}=\sum_jJ_{ij}\left[-n_j+\operatorname{Re}C_{ij}\right],\
\Sigma_{ij}=J_{ij}\left[\frac{n_i+n_j}{2}-C_{ji}\right]\ (i\ne j).
\label{eq:sm_real_selfenergy}
\end{equation}
Thus both parts of $\hat H_4$ contribute to the onsite and hopping corrections.

In the periodic bulk, we follow the symmetry-preserving branch with $n_A=n_B=\bar n$ and $\chi_m=\langle a_{n+m}^\dagger b_n\rangle$. Equation~\eqref{eq:sm_real_selfenergy} reduces to
\begin{equation}
\begin{aligned}
\mathcal H_r^{\mathrm{HF}}(k)&=\begin{pmatrix}D&-F(k)\\-F(k)^*&D\end{pmatrix},\
E_\pm^{\mathrm{HF}}(k)=D\pm|F(k)|,\\
D&=\epsilon_0-\frac{t\bar n}{S}+R,\
F(k)=t\left(1-\frac{\bar n}{S}\right)q_r(k)+K(k),\\
K(k)&=\sum_{m\geq0}J_m\chi_m^*e^{-ikma},\ R=\operatorname{Re}K(0).
\end{aligned}
\label{eq:sm_bulk_hf}
\end{equation}
Let $\langle X\rangle_k\equiv(a/2\pi)\int_{-\pi/a}^{\pi/a}X(k)\,dk$, $\widetilde q(k)=F(k)/|F(k)|$, and $f_\pm(k)=\{\exp[E_\pm^{\mathrm{HF}}(k)/(k_BT)]-1\}^{-1}$. The closed self-consistency equations are
\begin{equation}
\bar n=\frac12\langle f_-+f_+\rangle_k,\
\chi_m=\frac12\left\langle e^{-ikma}\widetilde q(k)^*[f_-(k)-f_+(k)]\right\rangle_k.
\label{eq:sm_bulk_closure}
\end{equation}
Both bands are retained and the equilibrium magnon chemical potential is $\mu=0$. Equivalently, $K(k)=(t/2S)\langle q_r(k-p)\widetilde q(p)[f_-(p)-f_+(p)]\rangle_p$, allowing evaluation by a Fourier convolution.

Two identities provide useful checks. First, $E_+^{\mathrm{HF}}+E_-^{\mathrm{HF}}=2D$ is independent of $k$, so both bands have identical bandwidths. Second, on the branch satisfying $F(-k)=F(k)^*$, $K(0)=R$ is real. Since $q_r(0)=1$, $D-F(0)=\epsilon_0-t$; for $F(0)>0$ this yields $E_-^{\mathrm{HF}}(0)=h$. The cancellation is consistent with uniform spin precession in the bulk uniform field. As $T\to0$, all normal occupations vanish and the bare Hamiltonian is recovered.

For the open chain, Eq.~\eqref{eq:sm_real_selfenergy} is iterated with independent local densities and bond coherences. The fields in Eq.~\eqref{eq:sm_fields} remain fixed. For either a bulk matrix or the full open-chain matrix, diagonalization supplies the thermal update
\begin{equation}
C_{ij}^{\mathrm{new}}=\sum_\lambda V_{i\lambda}^*V_{j\lambda}
\left[\exp\left(\frac{E_\lambda}{k_BT}\right)-1\right]^{-1}.
\label{eq:sm_covariance_update}
\end{equation}
In the bulk, $i,j$ are sublattice indices at fixed momentum. We initialize from the bare thermal covariance for the bulk and from the converged bulk covariance for the open chain, then mix successive updates. The boundary HF onsite terms are generally nonuniform, so exact bare chiral pinning and the bare participation identity need not survive.

To extract a localized HF profile, we track the two eigenstates with the largest total overlap with the bare subspace spanned by $L$ and $R$, checking that they remain in the bulk HF gap. If $U$ contains these two eigenvectors, diagonalizing $U^\dagger XU$, where $X_{n\alpha,n\alpha}=na$, yields the left and right components. The left profile is $p_n^{\mathrm{HF}}=\sum_\alpha|\psi_L^{\mathrm{HF}}(n,\alpha)|^2$, normalized over cells.

Normal-state solutions require positive excitation energies and small local depletion $n_i/S\ll1$. This static, leading-$1/S$ HF treatment describes thermal energy and wavefunction corrections; it does not compute collision-induced damping.

\section{Interaction-induced bandwidth and quantum metric length}
\label{sec:sm_qml_width}

To isolate the leading correction, evaluate the HF self-energy with the bare flat-band eigenstates. Their occupations $n_\pm^{(0)}=\{\exp[(\epsilon_0\pm t)/(k_BT)]-1\}^{-1}$ are independent of $r$. Define $\bar n_0=(n_-^{(0)}+n_+^{(0)})/2$, $\eta_0=(n_-^{(0)}-n_+^{(0)})/(2S)$, and $\alpha_m=SJ_m/t$. The bare covariance is $C_{AB}^{(0)}(k)=S\eta_0q_r(k)^*$. Fourier transformation therefore gives
\begin{equation}
\chi_m^{(0)}=S\eta_0\alpha_m,\
K^{(0)}(k)=t\eta_0G_r(k),\
G_r(k)=\sum_{m\geq0}\alpha_m^2e^{-ikma}
=r^2+\frac{(1-r^2)^2e^{-ika}}{1-r^2e^{-ika}}.
\label{eq:sm_bare_coherence}
\end{equation}
The product $J_m\chi_m^*$ changes the bond weights from $\alpha_m$ to $\alpha_m^2$, disrupting the cancellation responsible for exact flatness. Since $\sum_m\alpha_m^2=1$, $R^{(0)}=t\eta_0$. Expanding the magnitude of the HF hopping to first order gives
\begin{equation}
|F(k)|=t\left[1-\frac{\bar n_0}{S}+\eta_0 A_r(k)\right]+\cdots,\
A_r(k)=\operatorname{Re}[q_r(k)^*G_r(k)].
\label{eq:sm_expand_f}
\end{equation}
Consequently, to this order,
\begin{equation}
\begin{aligned}
E_-^{\mathrm{HF}}(k)&\simeq\epsilon_0-t+t\eta_0[1-A_r(k)],\\
E_+^{\mathrm{HF}}(k)&\simeq\epsilon_0+t-\frac{2t\bar n_0}{S}+t\eta_0[1+A_r(k)].
\end{aligned}
\label{eq:sm_leading_bands}
\end{equation}
The expansion uses the leading-$1/S$ self-energy; changes of occupations and eigenstates caused by self-consistency enter beyond this order on a smooth dilute branch. Since $|G_r(k)|\leq\sum_m\alpha_m^2=1$, $|A_r(k)|\leq1$, while $A_r(0)=1$. The two leading bandwidths are therefore
\begin{equation}
W_{\mathrm{QML}}=t\eta_0\left[1-\min_k A_r(k)\right],\
0\leq W_{\mathrm{QML}}\leq2t\eta_0.
\label{eq:sm_width_min}
\end{equation}

For completeness, the minimization can be evaluated explicitly. Setting $y=1-\cos(ka)\in[0,2]$, direct substitution gives
\begin{equation}
1-A_r(k)=
\frac{2r^2(1+r)y\left[(1-r)^2(r+3)+(3r-1)y\right]}
{\left[(1-r)^2+2ry\right]\left[(1-r^2)^2+2r^2y\right]}.
\label{eq:sm_rational_width}
\end{equation}
Maximizing this rational function yields
\begin{equation}
W_{\mathrm{QML}}=t\eta_0 B(r),\ B(r)=
\begin{cases}
\displaystyle\frac{r^2(1+r)(3+r)^2}
{P(r)+(1+r)\sqrt{(1+2r)(1-r^4)}},&0\leq r\leq r_c,\\[6pt]
\displaystyle\frac{4r^2}{1+r^2},&r_c\leq r<1,
\end{cases}
\
\begin{aligned}
P(r)&=(1+r+r^2)^2+r^2(2+r),\\
r_c&=\sqrt{\sqrt5-2}.
\end{aligned}
\label{eq:sm_closed_width}
\end{equation}
For $0<r<r_c$ the maximum occurs at an interior momentum; at $r_c$ it reaches $ka=\pi$ and remains there for larger $r$. Both branches agree at the crossover. Therefore, evaluating the correction at $ka=\pi$ alone misses the bandwidth for small $r$.

Finally, introduce $\Lambda=4\ell_{\mathrm{QM}}/a\geq1$ and invert Eq.~\eqref{eq:sm_qml}:
\begin{equation}
r=\sqrt{\frac{\Lambda-1}{\Lambda+1}},\
W_{\mathrm{QML}}=t\eta_0\,\mathcal F(\Lambda),\
\mathcal F(\Lambda)=B\!\left(\sqrt{\frac{\Lambda-1}{\Lambda+1}}\right).
\label{eq:sm_width_qml}
\end{equation}
The crossover is $\Lambda_c=(1+\sqrt5)/2$, and the upper branch simplifies to $\mathcal F(\Lambda)=2(1-\Lambda^{-1})$. The function increases from $\mathcal F(1)=0$ to $2$ as $\Lambda\to\infty$. At $T=0$, $\eta_0=0$ and the bandwidth vanishes. The comparison in the main text uses this prediction from the QML and bare occupations, whereas $W_{\mathrm{HF}}$ is extracted independently from the converged bands.

\end{document}